\documentclass[twocolumn]{aastex701}
\usepackage{booktabs}

\begin{document}

\title{The First Dynamical Masses for Double White Dwarfs}

\author[orcid=0000-0001-6098-2235,sname='Kilic']{Mukremin Kilic} 
\affiliation{Homer L. Dodge Department of Physics and Astronomy, University of Oklahoma, 440 W. Brooks St., Norman, OK, 73019 USA}
\email[show]{kilic@ou.edu}

\author[orcid=0000-0002-4462-2341,sname='Brown']{Warren R.\ Brown}
\affiliation{Center for Astrophysics, Harvard \& Smithsonian, 60 Garden Street, Cambridge, MA 02138 USA}
\email{wbrown@cfa.harvard.edu}

\author[orcid=0000-0002-6153-9304,sname='Barrientos']{Manuel Barrientos}
\affiliation{Homer L. Dodge Department of Physics and Astronomy, University of Oklahoma, 440 W. Brooks St., Norman, OK, 73019 USA}
\email{mbarrientos@ou.edu}

\author[orcid=0009-0004-1866-3643,sname='Galan Escorihuela']{Sergi Galán Escorihuela}
\affiliation{Alfons IV 65, 2-1, 08400 Granollers, Barcelona, Spain}
\email{labix7@gmail.com}

\begin{abstract}

We detect the photocenter orbit of 17 known compact double white dwarfs in Gaia DR4. 
We present a joint analysis of the radial velocity and astrometric orbits for these 17 systems, including seven double-lined spectroscopic binaries.
We constrain the dynamical masses for both white dwarfs in the latter systems, significantly expanding the dynamical mass measurements for white dwarfs. 
The masses range from 0.3 to $0.8~M_\odot$ and they are consistent with previous estimates based on radial velocity data. 
The two best constrained systems are L 870-2 and PG 1632+177 with total masses ($M_1+M_2$) of $1.00^{+0.25}_{-0.16}~M_\odot$ and $0.80^{+0.12}_{-0.09}~M_\odot$, respectively.
We further constrain the inclination angles for ten single-lined binary systems. We identify orbital periods, ranging from 5 days to 4 years, for 22 additional systems where previously
available radial velocity data could not constrain the relatively long orbital periods. 
Lastly, we expand our search to the ELM Survey sample, where we detect the reflex orbital motion of the closest ELM white dwarf known, 2MASS J050051.85$-$093054.9,
with a period of 9.5 h. These results highlight the power of joint radial velocity and astrometric constraints on the mass measurements of double white dwarfs.

\end{abstract}


\section{Introduction}

Double white dwarfs are likely progenitors of Type Ia supernovae \citep{iben84,webbink84}, and they represent some of the strongest sources of gravitational waves in the mHz
frequency range of the Laser Interferometer Space Antenna \citep{ruiter10,lisa12,korol22,kupfer24,barrientos25}.  Typically radial velocity (RV) observations and spectroscopic modeling are used 
to constrain the physical parameters of each star and obtain model-dependent masses. Targeted surveys, like the ESO Supernovae Type Ia Progenitor Survey \citep[SPY,][]{napiwotzki20},
the ELM Survey \citep{brown22,kosakowski23}, and the DBL Survey \citep{munday24,munday25} identified several hundred compact binary white dwarf systems using RV observations.
Photometric searches \citep[e.g.,][]{burdge20a} further expanded this sample. None of these systems had dynamical mass measurements prior to Gaia DR4.

Dynamical mass measurements for white dwarfs are rare. Traditionally, dynamical masses for white dwarfs came from Sirius-like binaries, where
the astrometry of the brighter companion can help constrain the orbit. The best known example of course is Sirius itself, where \citet{bond17} measure $1.018 \pm 0.011~M_\odot$ 
for Sirius B. The second closest white dwarf, Procyon B, is also in a Sirius-like binary with an F5 subgiant in a 40.8 year orbit, where \citet{bond15} measure
a dynamical mass of $0.592 \pm 0.006~M_\odot$ using historical data and the Hubble Space Telescope observations over two decades. Other nearby white dwarfs with dynamical
mass measurements include 40 Eri B with $0.573 \pm 0.018~M_\odot$ \citep{mason17} and  Stein 2051 B with $0.605^{+0.105}_{-0.061}~M_\odot$, which was initially measured through
the relativistic deflection of background starlight \citep{sahu17} and later confirmed through RV and astrometry \citep{giovinazzi26}.

Recent works taking advantage of adaptive optics imaging surveys of long-term accelerating stars find a number of Sirius-like binaries and provide dynamical mass measurements
for the white dwarf companions. For example, \citet{bowler21} report $0.605^{+0.021}_{-0.022}~M_\odot$ for 12 Psc B and $0.609^{+0.010}_{-0.011}~M_\odot$ for HD 159062 B,
and \citet{brandt19} find $0.597\pm0.010~M_\odot$ for Gl 86B. 

Excluding Sirius B, the white dwarfs in the dynamical mass-constraint systems all have $M\approx0.6~M_\odot$. This is not surprising,
as the mass distribution of the white dwarfs in the solar neighborhood peaks at that value \citep{kleinman13,kepler19,kilic20,obrien24}. 
\citet{stefanik11} and \citet{zhang23} report dynamical masses for six additional white dwarfs in Sirius-like binaries, including three more stars near $0.6~M_\odot$ (HD 136138 B,
HD 114174 B, and HD 118475 B), a relatively massive white dwarf in HD 27483 B  with $0.798^{+0.100}_{-0.041}~M_\odot$, and lower mass white dwarfs in
HD 169889 B with $0.526^{+0.039}_{-0.037}~M_\odot$ and HD 27786 Ab with $0.443\pm 0.012~M_\odot$. 

To date, all white dwarfs with dynamical mass constraints are observed in long $P>>1$ yr binaries.  Unexplored are white dwarfs in binaries with hour- to day- long periods.
Here we take advantage of Gaia DR4 astrometry to measure the photocenter orbit of compact binary white dwarfs identified in the literature. We discuss our sample selection in
Section \ref{secsample}, and present the joint RV + astrometric orbit fits for double-lined white dwarfs in Section \ref{secdouble}. Section \ref{secsingle} presents our joint analysis of 10
single-lined systems, whereas Section \ref{sec0500} extends our analysis to the ELM Survey sample. We discuss the Gaia-only orbit detections in Section \ref{secgaia}, and conclude.

\section{The Sample}
\label{secsample}

We assemble a list of detached double white dwarfs with RV measurements from the SPY \citep{napiwotzki02,napiwotzki20,karl03,nelemans05} and DBL surveys \citep{munday24,munday25}, as well as other literature sources \citep{saffer88,marsh95,marsh95b,moran97,maxted02,morales05,bours14,debes15,hallakoun16,rebassa17,kawka17,kilic20b,kilic21c,vennes25,adamane26}. We discuss the ELM
Survey sample later in Section \ref{sec0500}. We merge the duplicate systems found, and end up with a list of 132 double white dwarfs with RV observations available in the literature;
57 of these systems have published spectroscopic orbits, including 35 systems with individual RV epochs published in the literature. 
We fit the Gaia DR4 per-CCD along-scan positions for these 132 double white dwarfs. For 35 systems with published individual RV epochs, we perform
joint fits to both Gaia and RV epoch data. 

Altogether 17 of the 57 systems with an RV orbit show the photocenter wobble, giving astrometric inclinations. Three of these systems have no published RV epochs, but they
are detected with their published periods and conjunction times from \citet{marsh95} as priors.
Among the 75 objects without an RV orbit, 22 show orbits or accelerations in the Gaia DR4 astrometry alone, with periods ranging from five days to beyond the 66 months
time span of Gaia DR4.

\begin{figure}
\center
\includegraphics[width=3.4in, clip=true, trim=0in 0in 0in 0in]{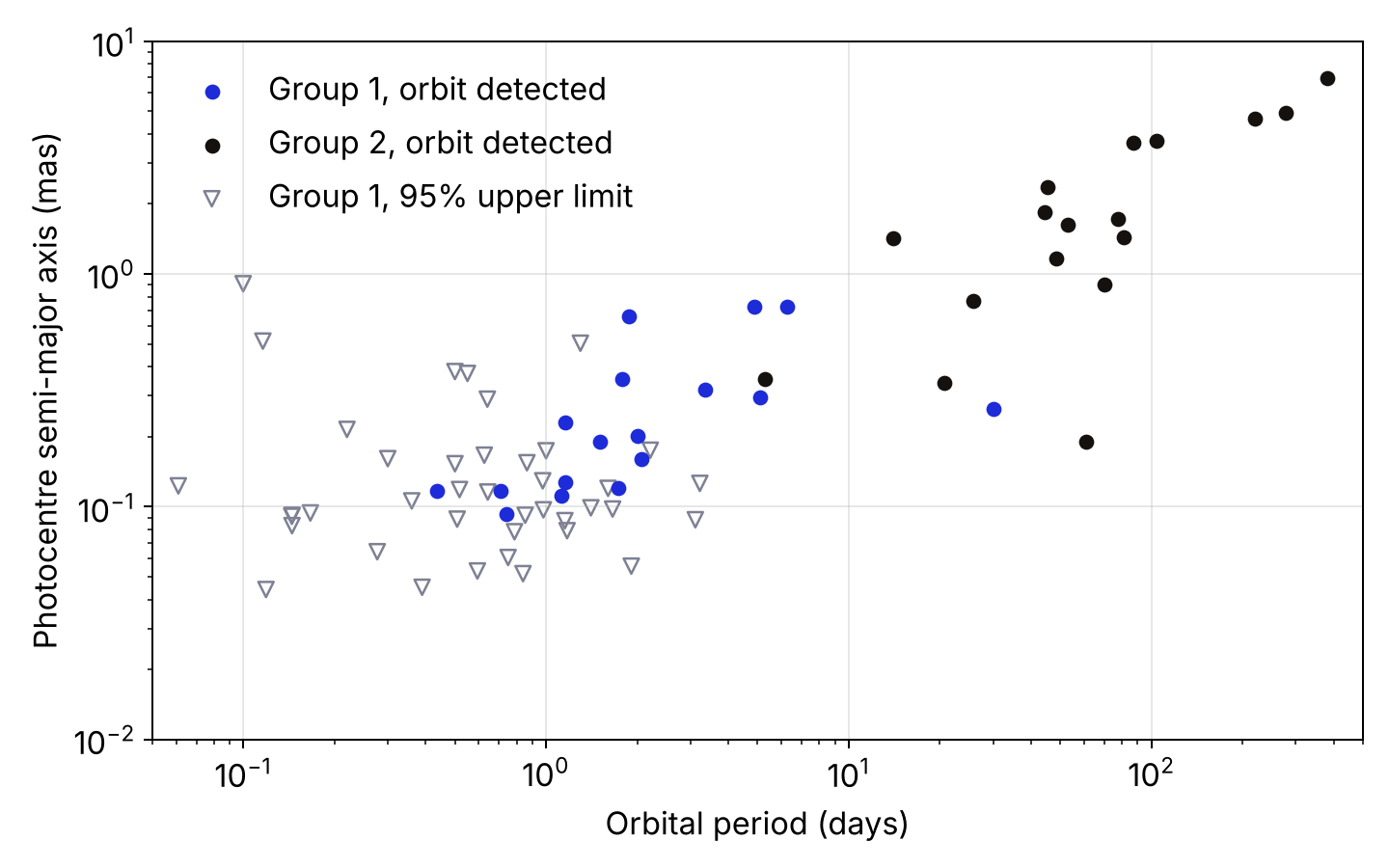} 
\caption{Photocenter's semi-major axis versus orbital period for the compact double white dwarfs in our sample. Blue points mark the systems with joint RV + astrometric fits,
whereas black points only have an astrometric orbit. Grey triangles show the 95\% upper limits to the semi-major axis of binaries without an astrometric detection.}
\label{fig1} 
\end{figure}

Figure \ref{fig1} shows the photocenter semi-major axis versus the orbital period for our sample. Group 1 represents 57 binaries with published RV orbits: blue points mark the
objects with an astrometric orbit also detected in Gaia DR4, and the triangles mark the 95\% upper limits on the photocenter motion of the rest of the sample. Most of the latter
systems have periods below one day, where the expected photocenter wobble is below a few hundredths of a milliarcsecond.
Group 2 represents the previously known double white dwarfs where the available RV data could not constrain an orbit due to relatively long orbital periods, but Gaia DR4 clearly
detects the photocenter wobble. These have orbital periods ranging from five days to several years. Hence, it is not surprising that previous RV observations could not constrain their
orbits.  

\section{Double-Lined Binaries}
\label{secdouble}

\begin{figure*}
\center
\includegraphics[width=5in, clip=true, trim=0.4in 0in 0in 1in]{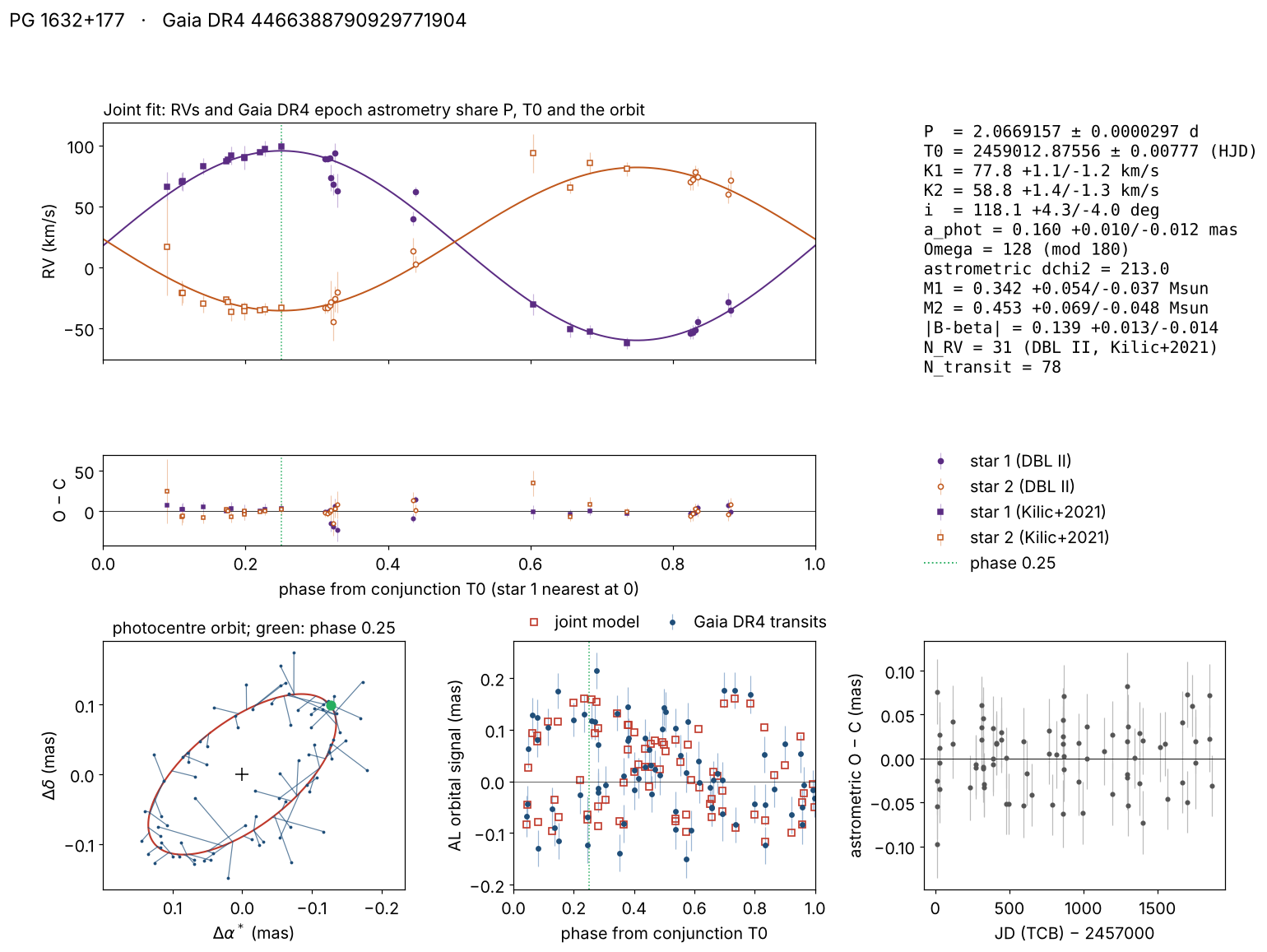} 
\caption{Joint fits to the radial velocities and Gaia epoch astrometry of PG 1632+177. 
{\it Top:} RV measurements (blue and red points) of the two components in each system. The solid lines show the best-fitting circular orbit for each component.
{\it Right:} The parameters for the best-fitting orbit. {\it Bottom:} Photocenter orbit on the sky along with the best-fitting orbit (left),  the along-scan orbital signal versus phase (middle),
and the astrometric residuals (right). The blue lines in the lower-left panel are the individual Gaia DR4 transits, drawn as their along-scan residuals from the fitted orbit (red ellipse).
The green dot marks phase = 0.25 in the same panel, where star 1 has its maximum redshifted radial velocity.}
\label{figjoint} 
\end{figure*}

For systems with published RV epochs in the literature \citep[e.g.][]{munday25}, we fit the RV data and the Gaia epoch astrometry together assuming a circular orbit with shared period $P$
and conjunction time $T_0$. We fit the observed velocities of each star in the system as $V_1 = \gamma_1 + \delta_k + K_1 \sin \phi$ and $V_2 = \gamma_2 + \delta_k - K_2 \sin \phi$,
where  $\gamma$ is the systemic velocity of each star, $K$ is the velocity semi-amplitude, $\phi$ is the orbital phase, $\phi = 2 \pi (t-T_0)/P$, with a velocity zero-point offset $\delta_k$ for each data set after the first, for example when RVs come from different papers, instruments or reductions (the same offset applies to both stars in a data set), and an RV jitter per star
(an extra error added in quadrature to the quoted RV errors and fitted, one value per star). The photocenter follows the orbit of star 1 scaled by a factor $(B - \beta) a$,
where $B = K_1/(K_1+K_2)$, $\beta$ is the G-band light fraction of star 2, and $a$ is the angular semi-major axis of the relative orbit. Star 1 is at its ascending node at phase 0.25. 
All parameters are sampled together with {\tt emcee} \citep{foreman13}; the five astrometric and two photocenter linear parameters are marginalised analytically.
 The starting period comes from a joint scan of RV and astrometric $\chi^2$ over the period aliases. For systems with no RV epochs in the literature, we used the published orbital period and
 conjunction time (if available) as priors. For detection, we require $\Delta \chi^2> 16.3$, which corresponds to a false-alarm probability of $<0.1$\% for the astrometric orbit in the joint fits.

\begin{figure*}
\center
\includegraphics[width=5in, clip=true, trim=0.4in 0in 0in 1in]{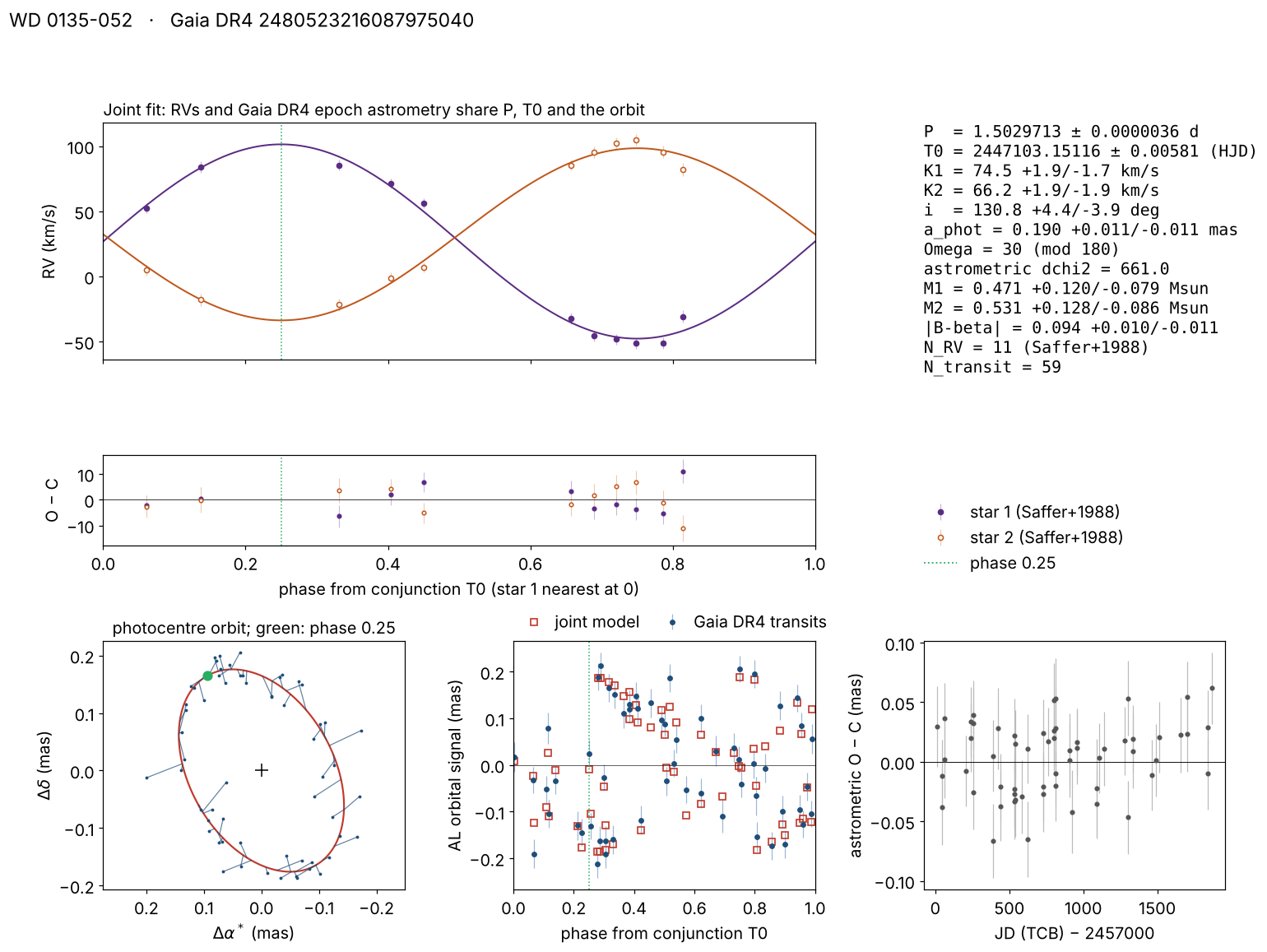} 
\caption{Same as Figure \ref{figjoint}, but for L 870-2 (WD 0135$-$052).}
\label{figjoint0135} 
\end{figure*}

\begin{table*}
\centering
\caption{Dynamical masses from the joint RV + astrometry fits for double-lined white dwarf binaries.
For all but one of the systems, there are two values of $\beta$ that reproduce the photocentre orbit.}
\label{tabjoint}
\footnotesize
\begin{tabular}{lrrrrrrrrr}
\toprule
Object & $P$ (d) & $K_1$ (km\,s$^{-1}$) & $K_2$ (km\,s$^{-1}$) & $i$ ($^\circ$) & $a_{\rm phot}$ (mas) & $M_1$ ($M_\odot$) & $M_2$ ($M_\odot$) & $\beta$ & $\Delta\chi^2$ \\
\midrule
WD 1534+503 & 0.709264 & $134.7 \pm 3.0$ & $87.3 \pm 3.4$ & $71^{+13}_{-15}$ & $0.117 \pm 0.027$ & $0.38^{+0.19}_{-0.06}$ & $0.58^{+0.28}_{-0.09}$ & 0.10 & 19 \\
WD 0311-649 & 0.739569 & $59.9 \pm 2.1$ & $86.7 \pm 1.6$ & $48^{+12}_{-14}$ & $0.093 \pm 0.013$ & $0.36^{+0.52}_{-0.13}$ & $0.25^{+0.35}_{-0.09}$ & 0.16 or 0.66 & 64 \\
L 870-2 (WD 0135-052) & 1.502971 & $74.5 \pm 1.8$ & $66.2 \pm 1.9$ & $131 \pm 4$ & $0.190 \pm 0.011$ & $0.47^{+0.12}_{-0.08}$ & $0.53^{+0.13}_{-0.09}$ & 0.44 or 0.62 & 661 \\
WDJ013812.93+444252.10 & 1.733121 & $82.8 \pm 3.1$ & $94.8 \pm 5.5$ & $118^{+14}_{-12}$ & $0.120 \pm 0.027$ & $0.78^{+0.52}_{-0.19}$ & $0.68^{+0.45}_{-0.16}$ & 0.16 or 0.77 & 25 \\
WDJ020847.22+251409.97 & 2.007634 & $84.1 \pm 3.5$ & $73.9 \pm 4.2$ & $73^{+4}_{-5}$ & $0.201 \pm 0.022$ & $0.45^{+0.08}_{-0.06}$ & $0.51^{+0.08}_{-0.06}$ & 0.28 or 0.79 & 135 \\
PG 1632+177 & 2.066916 & $77.8 \pm 1.1$ & $58.8 \pm 1.4$ & $118\pm4$ & $0.160 \pm 0.011$ & $0.34^{+0.05}_{-0.04}$ & $0.45^{+0.07}_{-0.05}$ & 0.43 or 0.71 & 213 \\
WD 1115+166 & 30.11381 & $37.2 \pm 2.4$ & $32.1 \pm 7.3$ & $77^{+7}_{-8}$ & $0.263 \pm 0.042$ & $0.53^{+0.29}_{-0.20}$ & $0.62^{+0.20}_{-0.15}$ & 0.42 or 0.66 & 71 \\
\bottomrule
\end{tabular}
\end{table*}

Figure \ref{figjoint} shows the results for a well-studied double-lined system in the literature. PG 1632+177 (left) was identified as a $2.050^{+0.011}_{-0.006}$ d SB2 binary by
\citet{kilic21} with model dependent component masses of $0.392^{+0.069}_{-0.059}$ and $0.526^{+0.095}_{-0.082}~M_\odot$. \citet{munday25} presented additional RV observations
of this system, which is included here (top panel). Our best-fitting model to the RV + Gaia epoch astrometry refines the orbital period to $2.0669157 \pm 0.0000297$ d, and constrains
the inclination of the binary to $i=118\pm4^{\circ}$ with a photocenter orbit semi-major axis of $0.16\pm0.01$ mas. An inclination above $90^{\circ}$ denotes retrograde (clockwise) apparent motion on the sky.
The bottom panels show the photocenter orbit on the sky along with the best-fitting orbit (red line, left panel), the along-scan orbital signal versus phase (middle), and the astrometric residuals (right). 
Based on the joint fits, the dynamical masses for the two stars are 
constrained to be $0.34^{+0.05}_{-0.04}$ and $0.45^{+0.07}_{-0.05}~M_\odot$, respectively. These are the first measurements of dynamical masses in double white dwarf systems,
and they are consistent with the previous spectroscopic measurements within the errors.

Figure \ref{figjoint0135} shows the joint RV + astrometric constraints on the first double-lined binary white dwarf discovered, L 870-2. \citet{saffer88} 
measured an orbital period of  $P = 1.55578$ d based on 13 epochs of spectra taken over 2.2 days in November 1987 (including 11 where the lines from both stars are resolved) and four
spectra taken in September 1987. We recover that period, if we include all 15 resolved epochs, but this period is inconsistent with Gaia astrometry. If we exclude the four RVs from
September 1987, however, our joint fit with Gaia astrometry gives $P = 1.5029713 \pm 0.0000036$ d \citep[see also][]{elbadry26b}. The RV residuals fall to the quoted errors with no extra jitter, and the astrometric
excess noise of 0.107 mas disappears. We adopt this fit; the published 1.55578 d is likely a cycle-count alias
in the data. Our joint fit gives a binary inclination of $131^\circ$ and component masses of
$0.47^{+0.12}_{-0.08}$ and $0.53^{+0.13}_{-0.09}~M_\odot$, respectively. Based on a model atmosphere analysis, \citet{bergeron89} obtained $0.47\pm0.05$ and $0.52\pm0.05~M_\odot$,
respectively. The spectroscopic masses and dynamical masses are in perfect agreement.

\begin{figure*}
\center
\includegraphics[width=5in, clip=true, trim=0.3in 0in 0in 1in]{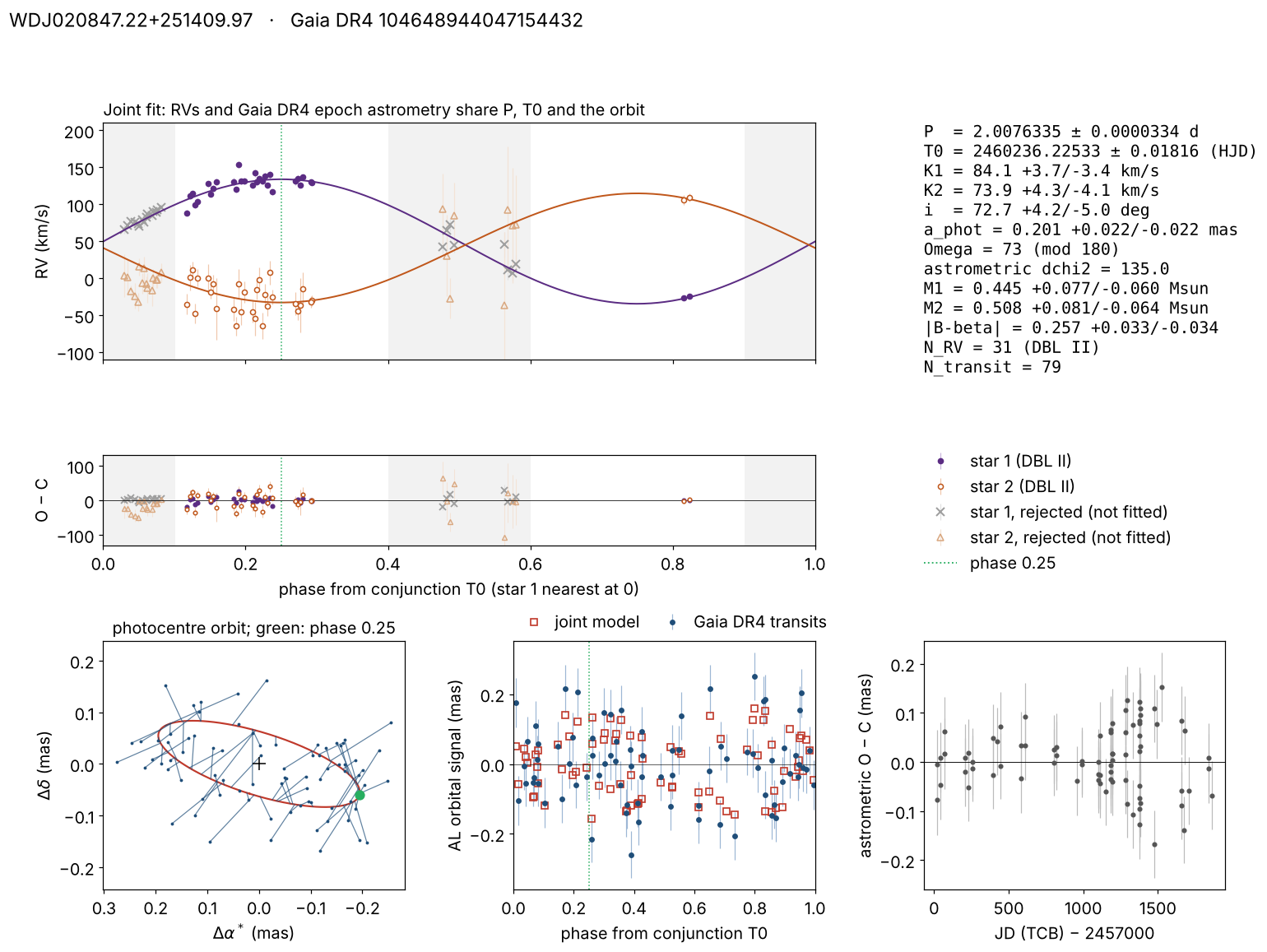} 
\caption{Joint fit to the radial velocities and Gaia epoch astrometry of WD J020847.22+251409.97 excluding the orbital phases between 0.9-0.1 and 0.4-0.6 (shaded regions). The symbols
are the same as in Figure \ref{figjoint}.}
\label{fig0208} 
\end{figure*}

Table \ref{tabjoint} presents the results from the joint fits to all seven double-lined spectroscopic binaries with dynamical mass measurements. This list alone provides dynamical mass
measurements for 14 individual white dwarfs. The masses range from about 0.3 to $0.8~M_\odot$, expanding the range of white dwarf dynamical masses measured in the literature.
Unfortunately, the dynamical masses for four of these objects are relatively uncertain. Inclination is poorly constrained
in these systems because the Gaia photocenter signal is small. For two stars that are almost equally bright, their light largely cancels out the photocenter motion. For example,
for WD 0311$-$649, where the two stars have similar temperatures (12,300 and 12,600 K), the relative orbit is $a \approx 0.37$ mas across, but the photocenter moves only
$0.093 \pm 0.013$ mas, leading to a loose constraint on inclination ($48^{+12}_{-14}$ deg) and the dynamical masses. An extended astrometric baseline from the full Gaia mission
would help constrain these systems better.

On the other hand, the dynamical masses are constrained to $\approx0.1~M_\odot$ or better for three of these double-lined binaries, PG 1632+177 and L 870-2  (discussed above) and
WDJ020847.22+251409.97. Figure \ref{fig0208} shows the results from our joint fits to the latter. \citet{munday24} report masses of $0.65^{+0.03}_{-0.02}$ and $0.48\pm0.02~M_\odot$
based on a model atmosphere analysis of this system. If we use all of the velocities for  WDJ020847.22+251409.97 reported in \citet{munday25}, we obtain $K_1 = 83.8 \pm 2.3$
and  $K_2 = 67.6 \pm 6.1$ km s$^{-1}$, which are consistent with the values reported in that paper. However, the best-fitting joint orbit indicates dynamical masses of $0.37^{+0.08}_{-0.07}$ and $0.46^{+0.07}_{-0.06}~M_\odot$. Taken at face value, the parameters for the cooler white dwarf in this system are consistent within the errors, but the dynamical mass measurement for
the hotter white dwarf would be significantly discrepant. However, this is likely due to problems with measuring accurate centroids for the Balmer line profiles of both stars near spectroscopic conjunction. 

The spectrum of J0208+2514 is dominated by the hotter star, with relatively weak absorption features from the cooler companion. This is evident in significantly larger RV scatter for the cooler companion in
Figure \ref{fig0208}. If we exclude the orbital phases between 0.9-0.1 and 0.4-0.6, where the line-blending is worst and therefore would have the strongest effect in measuring the RVs of the
fainter companion, we obtain a basically unchanged $K_1 = 84.1 \pm 3.5$, but a larger $K_2 = 73.9 \pm 4.2$ km s$^{-1}$, which result in dynamical masses of $0.45^{+0.08}_{-0.06}$ and
$0.51^{+0.08}_{-0.06}~M_\odot$. The revised dynamical mass for the hotter star is still discrepant at the $2\sigma$ level, but this is currently the best estimate available, and it highlights the
importance of accurate RV measurements for both components of these systems. Unfortunately, 27 of the 31 adopted epochs all lie on one side of the orbit between phases 0.1-0.3. Hence,
the RV orbit for WDJ020847.22+251409.97 could be significantly improved with additional high S/N spectroscopy near quadrature and over an extended orbital phase.

Finally, WD 1115+166 is another interesting case because it contains a DB white dwarf companion. \citet{bergeron02b} estimate $M\sim0.7~M_\odot$ for both stars in this system.
Our dynamical mass measurements are consistent with those model dependent estimates within the errors. For the DB white dwarf,
we find a mass of $0.62^{+0.20}_{-0.15}~M_\odot$. Admittedly, the errors are large, but to our knowledge, this is the first dynamical mass measurement for a DB white dwarf, and
therefore deserves attention.

 \subsection{Gravitational Redshifts}

\begin{table*}
\centering
\caption{Observed differences in systemic-velocity vs the predicted differences in gravitational redshifts of the double-lined spectroscopic binary white dwarfs in our sample.}
\label{tabredshift}
\footnotesize
\begin{tabular}{llrccc}
\toprule
Object & $T_{\rm eff,1}$ / $T_{\rm eff,2}$ & $\gamma_2-\gamma_1$ obs. & $v_{\rm gr,2}-v_{\rm gr,1}$ pred. & Obs.\ $-$ pred. & Off by \\
 & (K) & (km\,s$^{-1}$) & (km\,s$^{-1}$) & (km\,s$^{-1}$) & \\
\midrule
WD 1534+503 & 8{,}900 / 8{,}500 & $+16.6 \pm 2.8$ & $+13.9^{+10.4}_{-3.1}$ & $+1.8^{+5.1}_{-10.4}$ & 0.2$\sigma$ \\
WD 0311-649 & 12{,}300 / 12{,}600 & $-11.1 \pm 2.8$ & $-5.6^{+2.8}_{-10.7}$ & $-4.9^{+10.6}_{-4.1}$ & 0.7$\sigma$ \\
L 870-2 (WD 0135-052) & 7{,}470 / 6{,}920 & $+5.6 \pm 2.2$ & $+4.4^{+2.7}_{-1.7}$ & $+1.0^{+2.9}_{-3.6}$ & 0.3$\sigma$ \\
WDJ013812.93+444252.10 & 15{,}000 $\pm$ 200 / 8{,}100 $\pm$ 100 & $-1.8 \pm 6.0$ & $-8.2^{+5.2}_{-13.6}$ & $+8.1^{+12.3}_{-7.5}$ & 0.8$\sigma$ \\
WDJ020847.22+251409.97 & 21{,}200 $\pm$ 300 / 11{,}600 $\pm$ 200 & $-8.8 \pm 5.8$ & $+5.6^{+2.5}_{-2.1}$ & $-14.6 \pm 5.9$ & 2.5$\sigma$ \\
PG 1632+177 & 8{,}800 / 11{,}200 & $+5.3 \pm 1.6$ & $+6.3^{+2.0}_{-1.2}$ & $-1.1^{+1.8}_{-2.4}$ & 0.5$\sigma$ \\
WD 1115+166 & 22{,}090 / 16{,}210 (DA/DB) & $+5.9 \pm 5.4$ & $+8.1^{+7.0}_{-11.0}$ & $-2.5^{+13.0}_{-8.5}$ & 0.2$\sigma$ \\
\bottomrule
\end{tabular}
\end{table*}

\begin{figure}
\center
\includegraphics[width=3in, clip=true, trim=0in 0in 0in 0in]{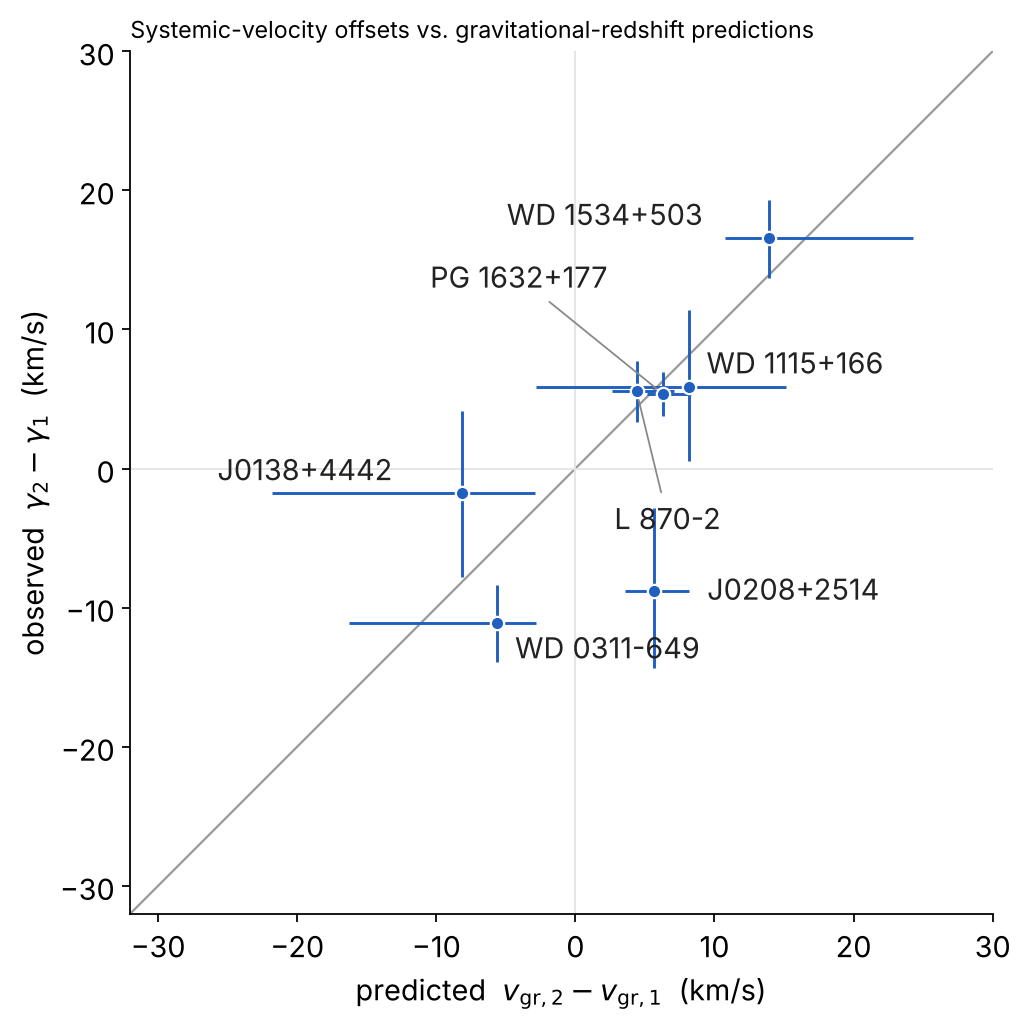} 
\caption{Differences in systemic-velocity vs the predicted differences in gravitational redshifts of the double-lined spectroscopic binaries in our sample.}
\label{figshift} 
\end{figure}

For a double-lined spectroscopic white dwarf binary, the difference between the gravitational redshifts of the two stars should appear as a difference in the systemic velocities. The gravitational
redshifts depend on the masses and radii of the two stars, therefore systemic velocity measurements provide an independent check on the masses.
We use the temperatures from \citet{kilic21} for WD 1534+503 and PG 1632+177, \citet{kilic20} for WD 0311$-$649, \citet{bergeron02b} for WD 1115+166, \citet{munday24} for the two
DBL systems (with their published uncertainties of 100-300 K; and $\pm500$ K adopted for all other stars), and the component temperatures of \citet{bergeron89} for L 870-2. We use
these temperatures along with the dynamical masses derived above and the radii from the \citet{bedard20} evolutionary sequences with thick hydrogen layers for DA stars and thin layers
for the DB star in WD 1115+166 to calculate gravitational redshifts of each white dwarf. 

Table \ref{tabredshift} and Figure \ref{figshift} compare the observed systemic velocity and gravitational redshift differences for the seven double-lined systems.
Six of the seven systems agree within $1\sigma$; WDJ020847.22+251409.97 is the only outlier that is $2.5\sigma$ off. Given the problems with
the RV orbit and the dynamical masses in WDJ020847.22+251409.97 mentioned above, this inconsistency is not surprising. Overall, this figure provides a consistency check of our dynamical mass
measurements.
 
\section{Single-Lined Binaries}
\label{secsingle}

\begin{table*}
\centering
\caption{Joint RV + astrometry fits for single-lined white dwarf binaries. There are no published RV epochs for three of these systems marked by $^\ddagger$. The joint fits for these stars use the published $P$, $T_0$, and $K$ from \citet{marsh95} as priors.} 
\label{tabsingle}
\footnotesize
\begin{tabular}{lccrlcccc}
\toprule
Object & $P$ (d) & $K_1$ (km\,s$^{-1}$) & $i$ ($^\circ$) & $a_{\rm phot}$ (mas) & $M_1$ ($M_\odot$) & $f(M)$ ($M_\odot$) & $M_2$, RV + $i$ ($M_\odot$) & $\beta$ \\
\midrule
WD 1013$-$010 & 0.436537 & $121.6 \pm 2.4$ & $128^{+14}_{-12}$ & $0.117 \pm 0.024$ &  $0.49 \pm 0.03$ & 0.081 & $0.58^{+0.30}_{-0.11}$ & $0.08^{+0.19}_{-0.17}$ \\
WD 1713+332$^\ddagger$ & 1.123358 & $55.8 \pm 0.8$ & $146^{+14}_{-15}$ & $0.112^{+0.016}_{-0.015}$ & $0.42 \pm 0.01$ & 0.020 & $0.44^{+0.56}_{-0.16}$ & $0.02^{+0.27}_{-0.16}$ \\
WD 1428+373 & 1.156749 & $68.1^{+1.9}_{-2.0}$ & $131^{+16}_{-13}$ & $0.128 \pm 0.024$ & $0.41 \pm 0.02$ & 0.038 & $0.38^{+0.27}_{-0.08}$ & $-0.13^{+0.24}_{-0.19}$ \\
WD 1022+050 & 1.157153 & $74.7 \pm 1.1$ & $40^{+7}_{-8}$ & $0.231 \pm 0.019$ & $0.44 \pm 0.02$ & 0.050 & $0.57^{+0.22}_{-0.10}$ & $0.11^{+0.13}_{-0.09}$ \\
WD 1447$-$190 & 1.790826 & $83.7 \pm 1.2$ & $124^{+10}_{-8}$ & $0.356 \pm 0.041$ & $0.41^{+0.10}_{-0.08}$ & 0.109 & $0.57^{+0.16}_{-0.09}$ & $-0.02^{+0.14}_{-0.12}$ \\
WD 0326$-$273 & 1.875533 & $95.3 \pm 0.7$ & $74.7 \pm 0.7$ & $0.658 \pm 0.012$ & $0.42 \pm 0.03$ & 0.168 & $0.57 \pm 0.02$ & $0.06 \pm 0.01$ \\
WD 1241$-$010$^\ddagger$ & 3.347480 & $68.4 \pm 0.9$ & $54^{+5}_{-6}$ & $0.320^{+0.028}_{-0.025}$ & $0.41 \pm 0.01$ & 0.111 & $0.59^{+0.10}_{-0.05}$ & $-0.02^{+0.07}_{-0.06}$ \\
WD 1317+453$^\ddagger$ & 4.871578 & $64.0 \pm 0.6$ & $52 \pm 2$ & $0.727 \pm 0.016$ & $0.41 \pm 0.02$ & 0.132 & $0.69 \pm 0.04$ & $0.01 \pm 0.02$ \\
WD 2032+188 & 5.084578 & $63.4^{+1.5}_{-1.6}$ & $110 \pm 6$ & $0.295 \pm 0.029$ & $0.44 \pm 0.02$ & 0.135 & $0.54^{+0.05}_{-0.03}$ & $-0.02^{+0.07}_{-0.06}$ \\
WD 1824+040 & 6.265957 & $61.9 \pm 0.6$ & $93.4 \pm 1.7$ & $0.721 \pm 0.015$ & $0.44 \pm 0.02$ & 0.154 & $0.52 \pm 0.01$ & $0.06 \pm 0.01$ \\
\bottomrule
\end{tabular}
\end{table*}

\begin{figure*}
\center
\includegraphics[width=5in, clip=true, trim=0.2in 0in 0in 1in]{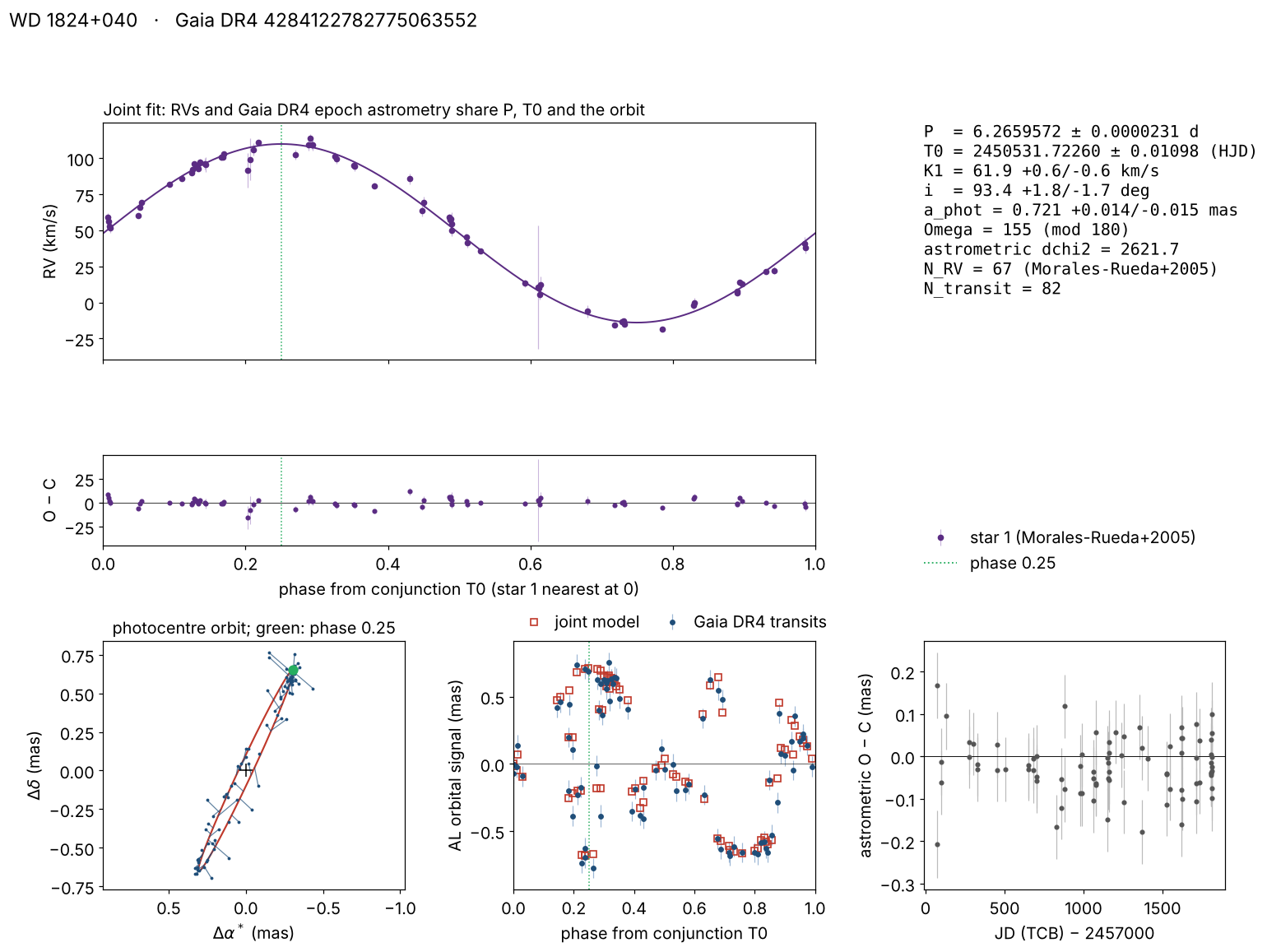} 
\caption{Joint fit to the radial velocities and Gaia epoch astrometry of the single-lined binary WD 1824+040. Panels and the symbols are the same as in Figure \ref{figjoint}.}
\label{figsingle} 
\end{figure*}

We detect the photocenter wobble of 10 single-lined spectroscopic binary white dwarfs, where the light is dominated by a low-mass white dwarf.  Because we have RV measurements for only
the brighter star in each system, the joint RV + astrometric fit gives the mass function and the inclination (from Gaia), but not independent dynamical masses. Nevertheless,
all 10 objects have model dependent mass estimates for the brighter white dwarfs in each system, which can be used to constrain the mass of the secondary. 

Figure \ref{figsingle} presents the results from our joint RV + astrometric fits to WD 1824+040 with RVs from \citet{morales05}. The joint fit achieves excellent precision for
the orbital period $P=6.265957 \pm 0.000023$ d, $K_1 = 61.9 \pm 0.6$ km s$^{-1}$, and the inclination (from Gaia) $i=93.4^{+1.8}_{-1.7}$ deg. The orbit is nearly edge-on.
\citet{gianninas11} provide a spectroscopic mass for WD 1824+040 of $0.44\pm0.02~M_\odot$ based on high S/N spectra. Given the results from our joint fit, this mass estimate
provides excellent constraints on the secondary star, where the best-fitting orbit requires a $0.52 \pm 0.01~M_\odot$ white dwarf companion that contributes about 6\% of the G-band light. 

Table \ref{tabsingle} presents the results for all 10 single-lined binaries with joint RV + astrometric fits. Three of these systems, WD1241$-$010, WD 1317+453, and WD 1713+332, have no
published RV epochs, but they have $P$ (including period aliases for the latter two) and $T_0$ measurements from \citet{marsh95}. We use these as priors in our fits. Gaia astrometry
confirms and refines the orbital period for WD1241$-$010, selects the second alias from \citet{marsh95} for WD 1713+332 as the true period, and results in a slightly different period for WD
1317+453. We adopt the primary masses for all but one of these targets from \citet{gianninas11}, where we correct the 1D atmosphere model parameters, if applicable, using the 3D model
corrections from \citet{tremblay13}. For WD 1447$-$190, we adopt the spectroscopic mass from \citet{kilic20b}. 

WD 0326$-$273 is very similar to WD 1824+040, and it represents one of the best-constrained cases, where the secondary star has $M=0.57\pm 0.02~M_\odot$, and contributes
about 6\% of the light in the G-band. For WD 1447$-$190, the companion is nearly dark, which is consistent with the $T_{\rm eff}\sim5000$ K estimate of \citet{kilic20b} for the companion. 
The mass functions for many of these targets are well measured from the RV data, but the resulting mass estimates for the companions
are relatively uncertain due to imprecise inclinations from the astrometry. 

Interestingly, two of these binaries have nearly equal-mass components; WD 1428+373 and WD 1713+332, though the fainter stars in both systems have relatively uncertain masses.
The remaining eight systems involve 0.4-0.5 $M_\odot$ white dwarfs with fainter and more massive $\sim0.5-0.7~M_\odot$ companions. Even though the joint RV + astrometric fits
do not provide model-independent dynamical masses for single-lined binary white dwarfs, they can still provide strong constraints on the architectures of these binaries.
The more massive companions typically contribute a few per cent of the G-band light in these single-lined white dwarf binaries.
 
\begin{figure*}
\center
\includegraphics[width=5in, clip=true, trim=0.2in 0in 0in 1in]{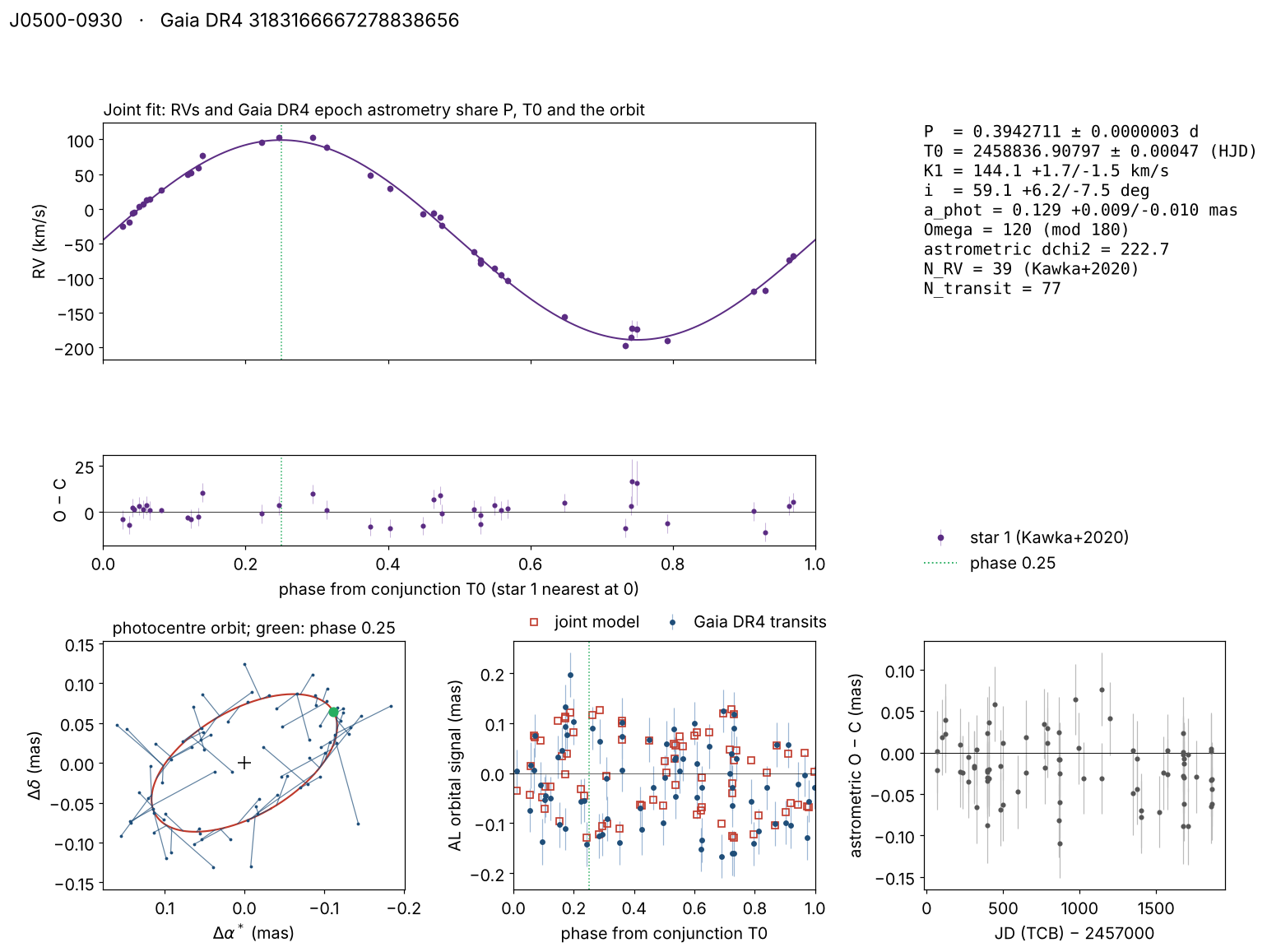} 
\caption{Joint fit to the radial velocities and Gaia epoch astrometry of the single-lined ELM white dwarf binary 2MASS J050051.85$-$093054.9.}
\label{figorbit} 
\end{figure*} 
 
\section{The Astrometric Orbit for an ELM White Dwarf}
\label{sec0500}

In this section, we expand our analysis to more than 200 ELM white dwarfs and candidates with $M\lesssim0.3~M_\odot$ identified through the ELM Survey \citep{brown10,kilic10a,brown22,kosakowski23}. These compact double white dwarf binaries have periods ranging from 12 min \citep{brown11} to about 1.5 d.
Unfortunately, almost all are too compact and too distant for their photocenter motion to be detected by Gaia. However, we have one Gaia detection, that of the closest ELM
binary known!

2MASS J050051.85$-$093054.9 (hereafter J0500$-$0930) is the nearest known ELM white dwarf binary at 72 pc with a 9.5 h period \citep{kawka20,kosakowski20}.
The orbital period is confirmed through both RV measurements and a Doppler beaming signal in the TESS data. It is a single-lined binary, where the  $0.17\pm0.01~M_\odot$
white dwarf dominates the light. The RV observations alone cannot constrain the orbital inclination, hence the companion mass is unconstrained based on the currently available data.
J0500$-$0930 has an orbital period that is slightly shorter than that of WD 1013$-$010, and it is at the limit of what Gaia can detect through its epoch astrometry.

Figure \ref{figorbit} shows our joint RV + astrometry fits to J0500$-$0930. Here, we rely on the velocities from \citet{kawka20} that cover essentially all orbital phases. The RVs presented
in \citet{kosakowski20} did not constrain either quadrature in this system, so the period derived from those velocities picks an alias instead. \citet{kawka20} report an orbital period
of $P=0.3942711 \pm 0.0000007$ d and $K_1=143.7 \pm 0.9$ km s$^{-1}$.  Our joint fit is essentially identical with $P=0.3942711 \pm 0.0000003$ d, $K_1 = 144.1^{+1.7}_{-1.5}$ km
s$^{-1}$, $a_{\rm phot}=0.129$ mas,  $i=59.1^{\circ}$ (as determined from astrometry), and $a_{\rm phot} \sin i = 0.110^{+0.013}_{-0.014}$ mas. 
Gaia also detects the white dwarf’s Doppler beaming in phase with the RV curve. DR4 epoch photometry gives a $G$-band amplitude of $1050 \pm 159$ ppm with the flux
maximum at RV phase $252 \pm 12^\circ$, which is consistent with the expected Doppler beaming peak at $270^\circ$ within the errors.  

In a single-lined binary, the observed RVs independently fix the orbit of the visible star. The predicted size of the astrometric wobble for J0500$-$0930 is
$a_1 \sin i = K_1 P/2\pi = 0.073$ mas at the Gaia distance.
This is significantly smaller than the photocenter wobble detected in Gaia. The G-band photocenter cannot move more than the visible star does. Hence, the photocenter orbit is too large for the RV orbit. 
We split the Gaia epoch astrometry into two halves and redid the fits, but both halves recover the same astrometric parameters. Injecting a 0.073 mas astrometric signal at random
orientation returns a $\approx2$\% chance of obtaining $a \sin i \geq 0.110$ mas in Gaia DR4 epoch astrometry. 

\begin{figure}
\center
\includegraphics[width=3in, clip=true, trim=0in 0in 0in 0in]{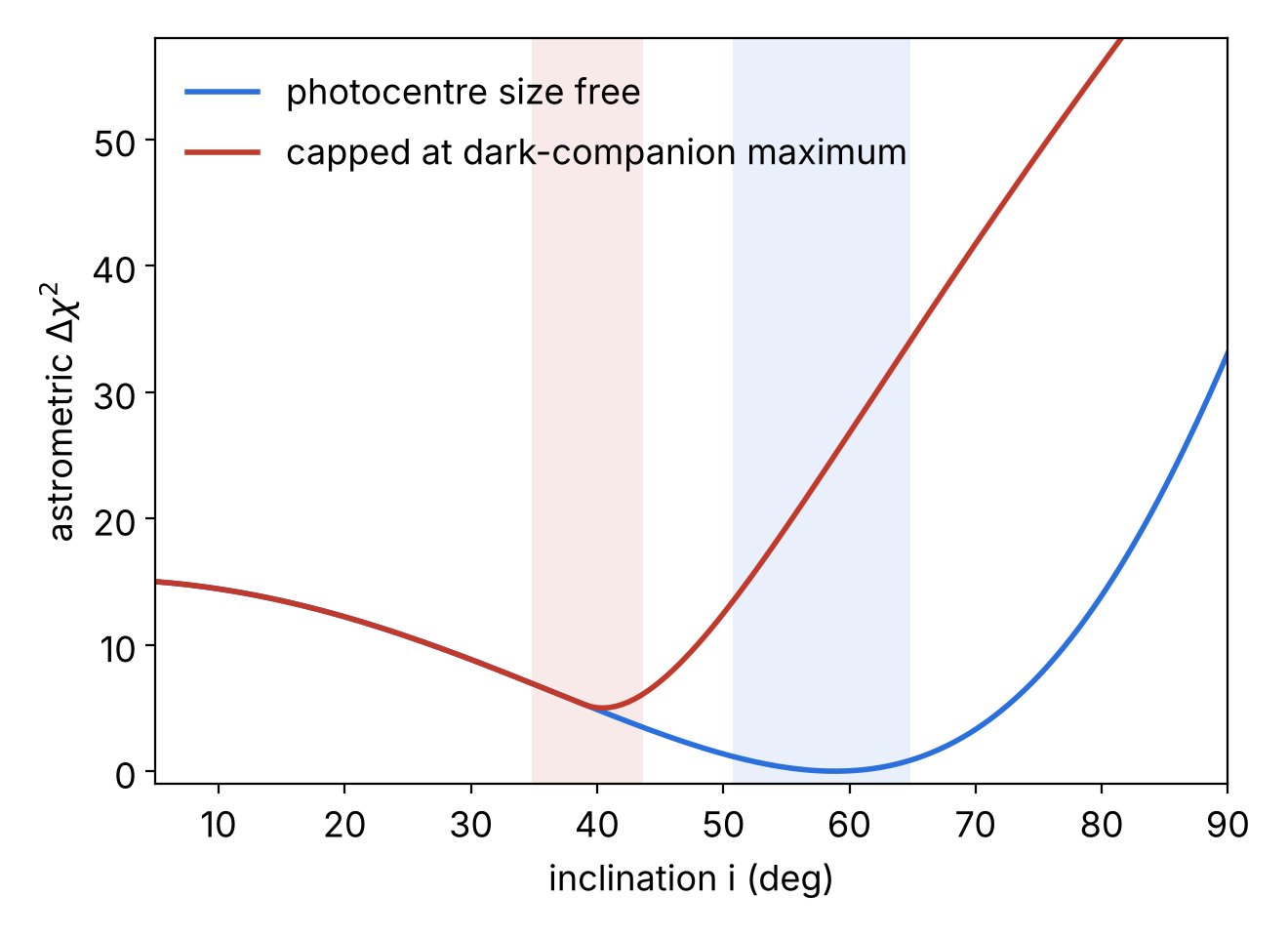} 
\caption{Astrometric $\Delta \chi^2$ versus inclination for J0500$-$0930 for a free photocenter size (blue) and for a size capped at the dark-companion maximum (red).}
\label{figchi} 
\end{figure}

Figure \ref{figchi} shows the results from an experiment where we show the astrometric $\Delta \chi^2$ as a function of inclination. The blue curve shows the results from the free fit,
where Gaia DR4 astrometry favors an inclination close to $59^\circ$. The red curve shows the $\Delta \chi^2$ of a model where the photocenter orbit is fitted with its size capped
at $a_1 = K_1 P \varpi /(2\pi \sin i)$. The best fit in this case is at $i = 40^{+3.6}_{-5.1}$ deg with $\Delta \chi^2=5$ relative to the free fit (blue curve).
This is only a $2\sigma$ tension, as the astrometry constrains the inclination only weakly in this system. In the capped fit the companion contributes essentially no G-band light, which is consistent
with the lack of an infrared excess in this system \citep{kawka20}. 

Adopting a mass of  $0.17 \pm 0.01~M_\odot$ for the ELM white dwarf and the capped solution (because it is the only solution that is consistent with the RV data), we obtain a mass of
 $0.71^{+0.21}_{-0.10}~M_\odot$ for the companion. \citet{brown16} found that ELM white dwarfs are typically found in binaries with a typical mass ratio of 1:4, where the companions
 have a mass distribution with a mean at $0.76~M_\odot$ (and a $0.25~M_\odot$ disperson). Hence, J0500$-$0930 represents a typical ELM binary. Potential explanations for its larger than
 expected astrometric wobble include a $2\sigma$ statistical fluctuation or a small systematic offset in a 0.1 mas and 9.5 hour signal from a G = 12.6 star. Extended astrometric data
 from Gaia DR5 may help resolve this discrepancy.

\section{Gaia only Detections}
\label{secgaia}

\begin{figure}
\hspace{-0.2in}
\includegraphics[width=3.7in, clip=true, trim=0.3in 0in 0in 1in]{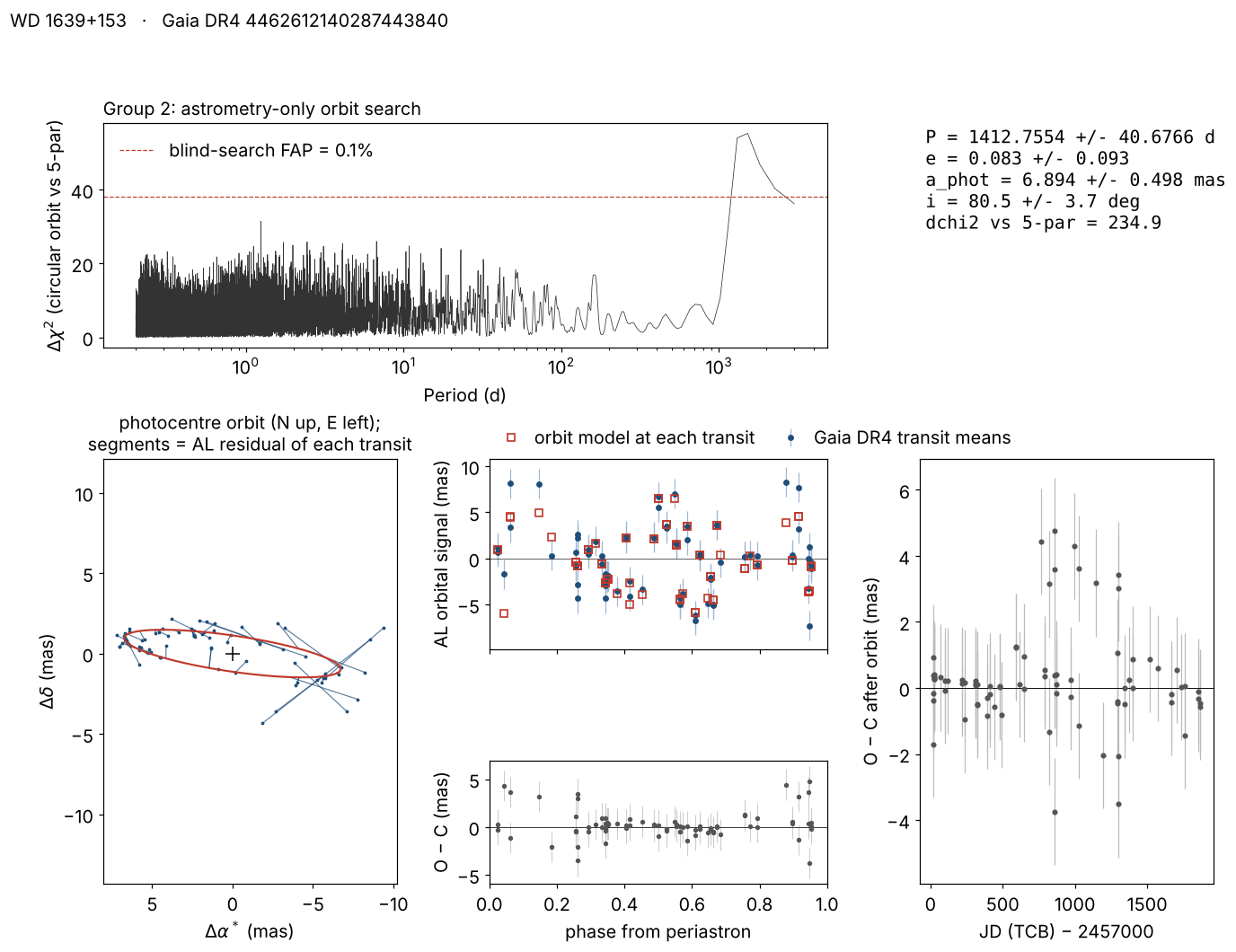} 
\caption{Fits to the Gaia epoch astrometry of WD 1639+153 confirms the $\approx$4 year period of astrometric orbit from \citet{harris13}.}
\label{figharris} 
\end{figure}

There are 22 additional known binary white dwarfs that have an astrometric orbit detected in Gaia DR4. Table  \ref{tabgroup2} presents the orbital parameters for these systems.
The periods range from 5.3 days to nearly 4 years. The longest period system, WD 1639+153, had a previous astrometric orbit from \citet{harris13}, but Gaia DR4 did not publish an
orbital solution for this system. Figure \ref{figharris} shows our fit to the Gaia epoch astrometry WD 1639+153; DR4 astrometry is consistent with a 4 year period as reported in
\citet{harris13}, but the extended baseline of Gaia DR5 would obviously help constrain this binary better.

\begin{table*}
\centering
\caption{Group-2 objects with orbits or accelerations detected in Gaia astrometry alone.}
\label{tabgroup2}
\footnotesize
\begin{tabular}{llrrrrl}
\toprule
Object & Literature type & $P$ (d) & $e$ & $a_{\rm phot}$ (mas) & $i$ ($^\circ$) & DR4 NSS \\
\midrule
WDJ024323.67-143957.37 & single-lined DWD (DBL) & 5.292 & 0.23 & 0.35 & 82 & OrbitalAlternative 5.29 d \\
WD 0101+048 & SB1 & 14.002 & 0.02 & 1.43 & 53 & Orbital 14.00 d \\
WDJ172740.51+102337.94 & single-lined DWD (DBL) & 20.621 & 0.23 & 0.34 & 77 & Orbital 20.62 d \\
WDJ204922.92+262517.50 & weaker double-lined candidate & 25.740 & 0.04 & 0.76 & 66 & Orbital 25.74 d  \\
WD 0142+312 & overluminous, no RV var. & 44.432 & 0.02 & 1.84 & 147 & Orbital 44.45 d \\
HE 0131+0149 & SB1 & 45.526 & 0.02 & 2.36 & 40 & Orbital 45.52 d  \\
WDJ084457.81+453632.94 & SB2 (DBL) & 48.611 & 0.04 & 1.16 & 91 & Orbital 48.61 d \\
WDJ211927.07-030002.38 & double-lined candidate & 52.772 & 0.28 & 1.62 & 60 & Orbital 52.71 d  \\
WD 0128-387 & SB2 & 60.988 & 0.47 & 0.19 & 123 & OrbitalAlternative 60.80 d  \\
WDJ231443.05-073417.85 & single-lined DWD (DBL) & 69.856 & 0.02 & 0.90 & 60 & Orbital 69.89 d  \\
WD 0216+143 & SB1 & 77.634 & 0.03 & 1.73 & 45 & Orbital 77.64 d  \\
WDJ205650.56+062149.68 & single-lined DWD (DBL) & 81.204 & 0.07 & 1.43 & 129 & Orbital 81.23 d  \\
WD 1418-088 & overluminous, no RV var. & 87.500 & 0.01 & 3.68 & 112 & Orbital 87.49 d  \\
WDJ023117.04+285939.88 & single-lined DWD (DBL) & 103.90 & 0.02 & 3.74 & 48 & Orbital 103.91 d  \\
WD 2111+261 & overluminous, no RV var. & 219.55 & 0.09 & 4.64 & 70 & Orbital 219.58 d \\
WDJ225123.02+293944.49 & double-lined candidate & 278.03 & 0.01 & 4.92 & 98 & OrbitalAlternative 277.78 d \\
WDJ131257.90+580511.29 & single-lined DWD (DBL) & 381.52 & 0.01 & 6.96 & 92 & Orbital 381.40 d \\
WD 1639+153 & astrometric binary (cand.) & 1412.76 & 0.08 & 6.89 & 80 & \nodata \\
WDJ003045.78+273333.36 & single-lined DWD (DBL) & $>$1500 & \nodata & \nodata & \nodata & \nodata \\
WDJ192359.24+214103.62 & single-lined DWD (DBL) & $>$1500 & \nodata & \nodata & \nodata & \nodata \\
WDJ084417.70+750008.79 & single-lined DWD (DBL) & $>$1500 & \nodata & \nodata & \nodata & \nodata \\
WDJ233041.67+110206.43 & single-lined DWD (DBL) & $>$1500 & \nodata & \nodata & \nodata & OrbitalPoorlyConstrained 4084.01 d \\
\bottomrule
\end{tabular}
\end{table*}

Three of these systems with Gaia detected orbits, WD 0142+312, WD 1418$-$088, and WD 2111+261, were noted in the literature as binary white dwarfs, where the available RV
observations do not show any significant variations \citep{kilic20b}. Gaia DR4 finally confirms them as binary systems and constrains their periods to 44.4, 87.5, and 219.6 d, respectively.
Another system, WD 0101+048, has period estimates of either $\sim6.4$ or 1.2 d from \citet{maxted00}, but Gaia astrometry indicates a 14 d orbit instead. Furthermore, the double-lined
binary WD J084457.81+453632.94 has a maximum orbital period of 2.4 d in \citet{munday24}, but Gaia astrometry detects a 48.6 d orbit. It is not clear if this is the true orbital period of
this SB2 binary, or if it is the orbit of a tertiary companion. Additional RV observations should be able to choose between these two options for WD J084457.81+453632.94.
Finally, there are four single-lined binary systems at the bottom of Table \ref{tabgroup2} that show accelerations in Gaia, but the Gaia DR4 time span is not sufficient to constrain their
orbits. With its longer baseline, Gaia DR5 may be able to constrain these orbits as well.

\section{Conclusions}
\label{seccon}

We present an analysis of the previously known compact double white dwarfs using Gaia DR4 astrometry. We detect the photocenter orbit of 17 binaries with RV observations
in the literature, including seven double-lined spectroscopic binaries that provide dynamical masses for both white dwarfs in each system. The masses
range from 0.3 to $0.8~M_\odot$ and they are consistent with previous estimates based on radial velocity data. The two best constrained systems are
L 870-2 and PG 1632+177 with total masses ($M_1+M_2$) of $1.00^{+0.25}_{-0.16}~M_\odot$ and $0.80^{+0.12}_{-0.09}~M_\odot$, respectively.
WDJ020847.22+251409.97 is similar with a total mass of $0.95^{+0.16}_{-0.12}~M_\odot$, though additional RV observations would be helpful in constraining the velocities
of the faint companion in that system. 

We constrain the inclination angles for 10 single-lined binary systems using joint RV + astrometry. All 10 contain likely He + CO white dwarf systems with $\sim0.4+0.6~M_\odot$
components, respectively. We identify 22 additional systems where previously available radial velocity data
could not constrain the relatively long orbital periods. With Gaia DR4 astrometry, we measure orbital periods ranging from five days to four years, including four systems where the orbital period is longer than the Gaia DR4 time span. Furthermore, we expand our search to the $\sim200$ short period binary white dwarfs and candidates discovered in the ELM Survey, and
detect the reflex orbital motion of the closest ELM white dwarf known, 2MASS J050051.85$-$093054.9. The larger than expected astrometric signal in Gaia has a 2\% chance of being
a statistical fluctuation, and therefore it is not surprising that 1 out of $\sim200$ objects shows a detectable signal. With its extended 10.5 year baseline, Gaia DR5 will help improve
the astrometry for this system, as well as the other double white dwarfs analyzed in our sample.

The dynamical mass measurements presented here highlight the power of joint radial velocity and astrometric constraints on the mass measurements of double white dwarfs.
So far, we were able to obtain model-independent dynamical mass measurements for 7 double-lined systems. Spectroscopic follow-up of additional short period binary white dwarf
candidates with astrometric orbits from Gaia DR4 would be an excellent path forward in significantly expanding the number of dynamical mass measurements for double white dwarfs.
Recently, \citet{elbadry26b} identified 455 white dwarfs with high-quality orbits from Gaia DR4 and with periods ranging from 1.2 to 2600 d. Follow-up radial velocity observations of this
sample would help expand the number of dynamical masses for white dwarfs significantly. 

\begin{acknowledgements}

This work is supported in part by the NSF under grant AST-2508429, and the NASA under grants 80NSSC24K0380 and 80NSSC24K0436.

We used AI models, primarily Anthropic’s Claude Opus 5.5, in data analysis. All of the figures were prepared and verified by the authors using original code.
Although AI models accelerated the analysis, the human authors designed and executed all steps of the presented work.

This work has made use of data from the European Space Agency (ESA) mission Gaia (https://www.cosmos.esa.int/gaia), processed by the Gaia Data Processing and Analysis Consortium (DPAC, https://www.cosmos.esa.int/web/gaia/dpac/consortium). Funding for the DPAC has been provided by national institutions, in particular the institutions participating in the Gaia Multilateral Agreement.

\end{acknowledgements}


\end{document}